# Evaluating an Agentic Hyper-Communication Framework for Optimized Human Deliberation Across Distributed Teams

Louis Rosenberg[1] [1], Anita Williams Woolley[2] [2], Hans Schumann[1], Ganesh Mani[2] [3], and Gregg Willcox[1]

*[1]Unanimous AI, Arlington, Virginia, USA*
*[2]Carnegie Mellon University, Pittsburgh, Pennsylvania, USA*
*Louis@unanimous.ai, a2w@cmu.edu, hans@unanimous.ai, ganeshm@andrew.cmu.edu, gregg@unanimous.ai*

Abstract: Traditional many-to-many communication methods used among networked human groups can cause severe turn-taking bottlenecks and cognitive overload during high-stakes deliberations. To address these problems, an agentic hyper-communication framework was developed in which each human participant interacts with a dedicated AI agent. These Conversational Surrogate Agents synthesize and selectively distribute critical deliberative insights across human participants without the airtime constraints of traditional conversation. In a comparative study of 105 participants across 15 groups solving complex hidden-profile tasks, the hyper-communication system maintained high decision accuracy (93.3%) comparable to standard group discussion (92.3%) while achieving a statistically significant 19% reduction in decision convergence time ($p = 0.023$). These findings suggest that agent-mediated hyper-communication among networked teams can streamline information flow and significantly enhance deliberation speed in time-critical operational environments.

## 1 INTRODUCTION

We rely on groups to make critical decisions under time pressure in many situations, such as emergency response, national defense, disaster relief, and even financial markets. Under these conditions, groups need to rapidly share vital information, coordinate actions, make critical evaluations, and efficiently reach accurate decisions under significant time constraints. The quality of collective information processing is vital, as each participant often possesses essential knowledge, details, or understanding due to their unique expertise and/or distinct perspective on the situation. Consequently, the rapid and effective exchange of time-critical inputs is essential for establishing shared situational awareness, analyzing the problem, and developing the best solution.

Traditionally, groups collaborating under time pressure use many-to-many communication methods, such as live audio and/or video conferences or real-time text-based tools to share information and converge on solutions. Despite widespread adoption, traditional many-to-many communication methods impart significant operational drawbacks that limit collective information processing efficiency and effectiveness. Two primary culprits are airtime bottlenecks and cognitive overload, especially among teams with greater than 3 to 5 participants [1-3].

Airtime bottlenecks occur primarily when decision making groups use synchronous audio or video conferencing for communication, where only one person at a time can speak. This creates a structural constraint on the amount of information each person can express, with the added difficulty of not knowing in advance which contributor’s input may be more or less valuable to the quality of the outcome. As a consequence, this serial communication process can significantly reduce decision quality by delaying or preventing the sharing of essential information [4,5].

By contrast, text-based tools enable dissemination of information by all contributors simultaneously,

[1] https://orcid.org/0000-0003-3457-1429
[2] https://orcid.org/0000-0003-0620-4744
[3] https://orcid.org/0000-0002-2170-7414

avoiding the airtime constraints but introducing an inverse problem – a “wall of text” that can lead to information overload [6]. The continuous stream of content forces participants to constantly shift their attention between reading a mounting backlog of messages and selectively responding with their own insights or counterpoints. The inherent limitations of human cognition can easily lead to critical details getting lost in the threads of conversation and can overwhelm some members to the point of diminishing their engagement in the conversations, which often becomes dominated by a smaller subset [7].

A related risk of both synchronous audio/video and text-based communication in high-stakes tasks stems from the added cognitive strain of monitoring a group communication channel to receive critical information, alongside task-specific responsibilities, often in complex dynamic environments [8]. The resulting context-switching not only poses risks for the quality of communication but can also jeopardize performance of parallel task-specific efforts [9,10]. Consequently, time-pressured communication over traditional audio/video or text-based channels poses significant hurdles to effective transfer of vital information and insights, creating major barriers to effective decision making and problem solving.

To overcome the limitations of many-to-many communication architectures, this paper builds on recent research demonstrating and evaluating an agentic *hyper-communication* paradigm referred to in prior publications as *Hyperchat AI* [11,12]. This novel method leverages large language model (LLM) capabilities and pairs human participants with AI agents called *Conversational Surrogates* [12].

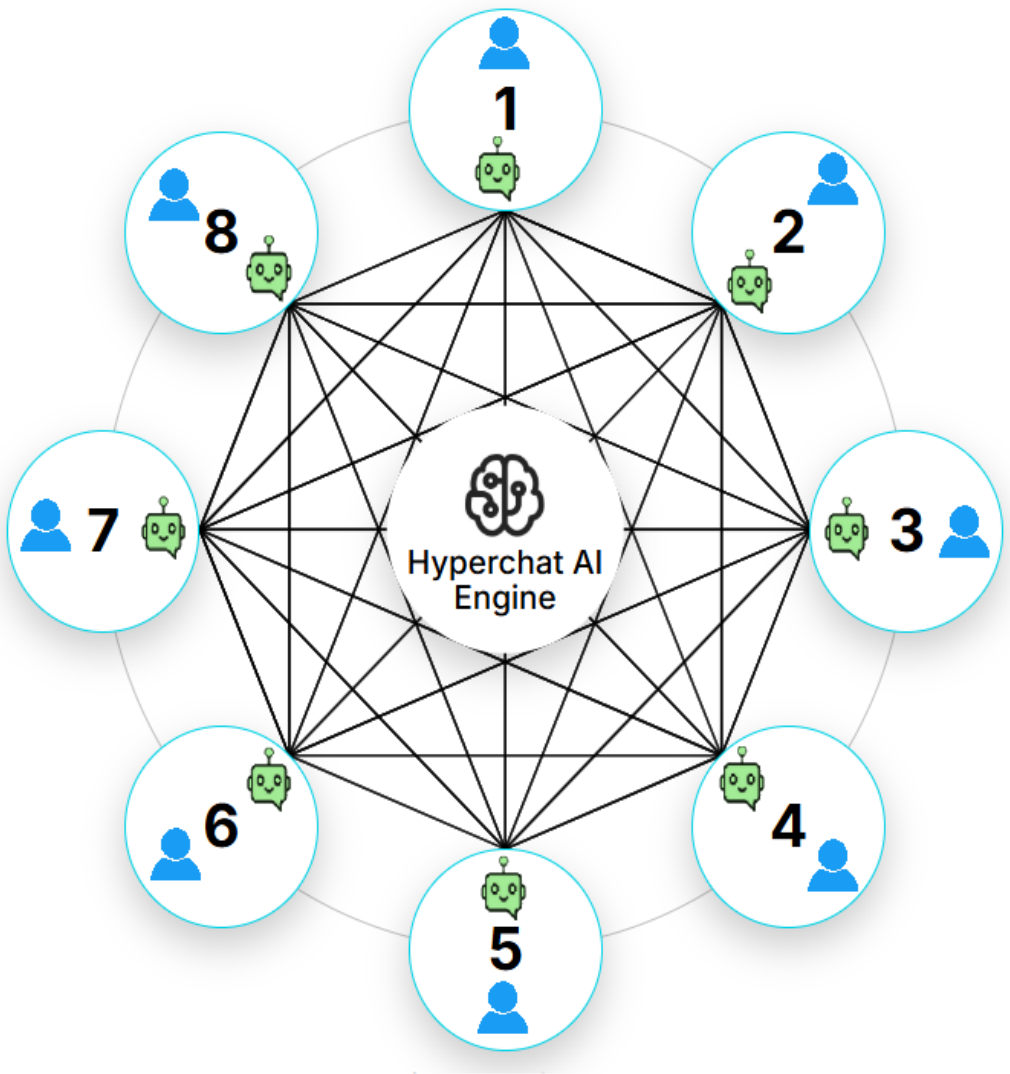

Figure 1: Hyper-communication structure with 8 humans, each supported by an AI agent, all agents hyper-connected.

As shown in Fig. 1, each participant converses with a Conversational Surrogate Agent that is tasked with (i) capturing their local insights and (ii) selectively sharing those insights with one or more other AI agents, which in turn convey the insights to their associated human users. This creates a hyper-connected structure in which insights (e.g., ideas, observations, assessments, opinions, and arguments) can selectively pass from any group member to any other through the network of intervening AI agents.

Prior research on hyper-communication has focused on enabling large groups to hold efficient real-time discussions by pairing each Surrogate Agent with a small subgroup of human participants. For example, this structure can enable a productive real-time conversation among 100 people by dividing the group into 25 hyper-connected subgroups, each with four humans and one surrogate agent [11-13]. While Hyperchat AI improves upon the outcomes of real-time discussion in large groups, it can still pose some of the hurdles related to airtime bottlenecks or cognitive overload mentioned previously, and thus continued development of new tools for time constrained decision making is needed.

In this new study, we examine a *fully distributed* hyper-communication structure characterized by (a) a 1:1 ratio where each human participant is supported by a dedicated AI agent, and (b) hyper-connection among all of the AI agents, enabling them to integrate information and selectively relay insights to their individual team members. We anticipate that this configuration, referred to herein as *Hypercom,* would be beneficial in many real-world contexts involving decision making under time pressure, particularly where participants holding essential information need to engage in communication while executing their core task responsibilities. Examples might include crisis response teams with members in the field executing their primary role while also updating other supporting units, or military units assessing a developing threat, where members are continuously monitoring their assigned sector alongside a busy communication channel to send and receive updates to support the commander’s decision making.

Importantly, this parallelized Hypercom structure can enable a “multiplexed” conversation among any number of participants, enabling them to both send and receive insights more efficiently, without airtime limitations, and in a manner that better accommodates the temporal flow of their primary task. In addition to sharing information more efficiently, receiving information is also more efficient as each AI agent is designed to act as a personalized synthesizer of the relevant and novel information available in other participants’ communications. This should also mitigate the information overload problem inherent in other tools, as each agent is designed to convey only the information that is unique and relevant for their human counterpart. This communication paradigm also reduces the task-switching burden by enabling each human participant to influence the timing of their own communication, to better inter-leave it with their other time-sensitive task demands. In this way, this unique agent-mediated architecture has the potential to be a highly efficient, scalable method for communication among networked human teams engaged in high-stakes collaborative activities.

## 2 COMPARATIVE STUDY

To examine the efficiency and effectiveness of the Hypercom communication paradigm, we wanted to design a study where groups work on a complex, time-pressured decision task for which every participant possesses essential input. Hidden profile decision tasks are a class of problems used in traditional group decision making research in which information about a critical decision is divided among participants such that the correct solution is hidden from any one individual participant, only becoming apparent when all participants sufficiently pool and integrate their unique knowledge [14-16]. Therefore, we developed two unique hidden profile tasks structured such that the correct solution could only be identified by integrating multiple pieces of essential information from each participant in the group.

In our experiment, groups of 7 or 8 participants worked to solve each scenario together in real-time, which involved identifying a single guilty perpetrator from among ten suspects in a crime-based scenario. Scenario A was a simulated bombing attempt, and Scenario B was a simulated cyber-terrorism attempt. Information (i.e., clues) was distributed such that each participant received a unique, non-overlapping clue sheet on their local computer that contained five “crime scene clues” and “ten suspect-specific clues.” The underlying logic matrix required the convergence of a 24-fact critical chain—composed of exactly two necessary facts per participant (one crime scene clue and one suspect clue) to uniquely determine the correct suspect and rule out all other suspects.

To impart sufficient cognitive load, the clues featured numerous false-positive indicators ("traps"). Each participant's isolated clue sheets included paired local distractors designed to strongly implicate an incorrect suspect when viewed without additional context provided by other participants. Disproving these localized false leads required complex dynamic interaction among team members. Consequently, finding the correct suspect required synthesis of diverse information across all participants.

Using these two deduction tasks, “Scenario A” and “Scenario B,” teams of human test subjects were tested in two experiment conditions: (Condition 1) as a single conversational group in a standard chat-room environment similar to Slack or Microsoft Teams, and (Condition 2) in a network of separate chat-rooms, each containing a single member of the human team and a dedicated conversational AI agent for that single team member to communicate with. As described above, the separate chat rooms were then connected using the novel hyper-communication paradigm, enabling AI agents to share insights and information across and among the human team.

Groups worked on one of the two hidden profile problems using the novel hyper-communication paradigm, in which each participant was paired with a Conversational Surrogate Agent. The agent was designed to evoke insights from their human user through natural conversation and pass those insights to a real-time processing module that assessed that human user’s changing sentiment and reasoning with respect to each of the suspects under evaluation. In addition, each Surrogate Agent was designed to receive insights captured from other team members and express them conversationally to their paired user. In this way, the set of agents were hyper-connected such that assessments and reasoning from any one human team member could be passed to any other human team member through their paired AI agent as natural conversation [12]. This structure is often referred to as a “hyper-swarm” because it shares core properties with biological swarms but enables a fully-connected network across team members [17].

Importantly, information is not passed randomly among team members in the hyper-communication system. Instead, a processing module referred to as the Conversational Matching Engine (CME) works to optimize information flow by dynamically tracking and intelligently distributing deliberative insights in real time. As shown in Fig 2., the CME maps ongoing views, opinions, arguments and counterarguments into a structured taxonomy and identifies which unique points maximally challenge the views of each human participant at any moment in time. Surrogate Agents leverage this assessment, enabling them to conversationally inject content that is most likely to cause their partnered user to either (a) update their mental model based on new facts or perspectives surfaced by other team members, or (b) push back on points expressed by one or more other members that conflict with their own understanding of details or reasoning that govern the issue at hand. It should be noted that the CME system was not designed for this particular hidden profile task but is a general-purpose hyper-connection system for group deliberation that has been tested in many other contexts [12,18].

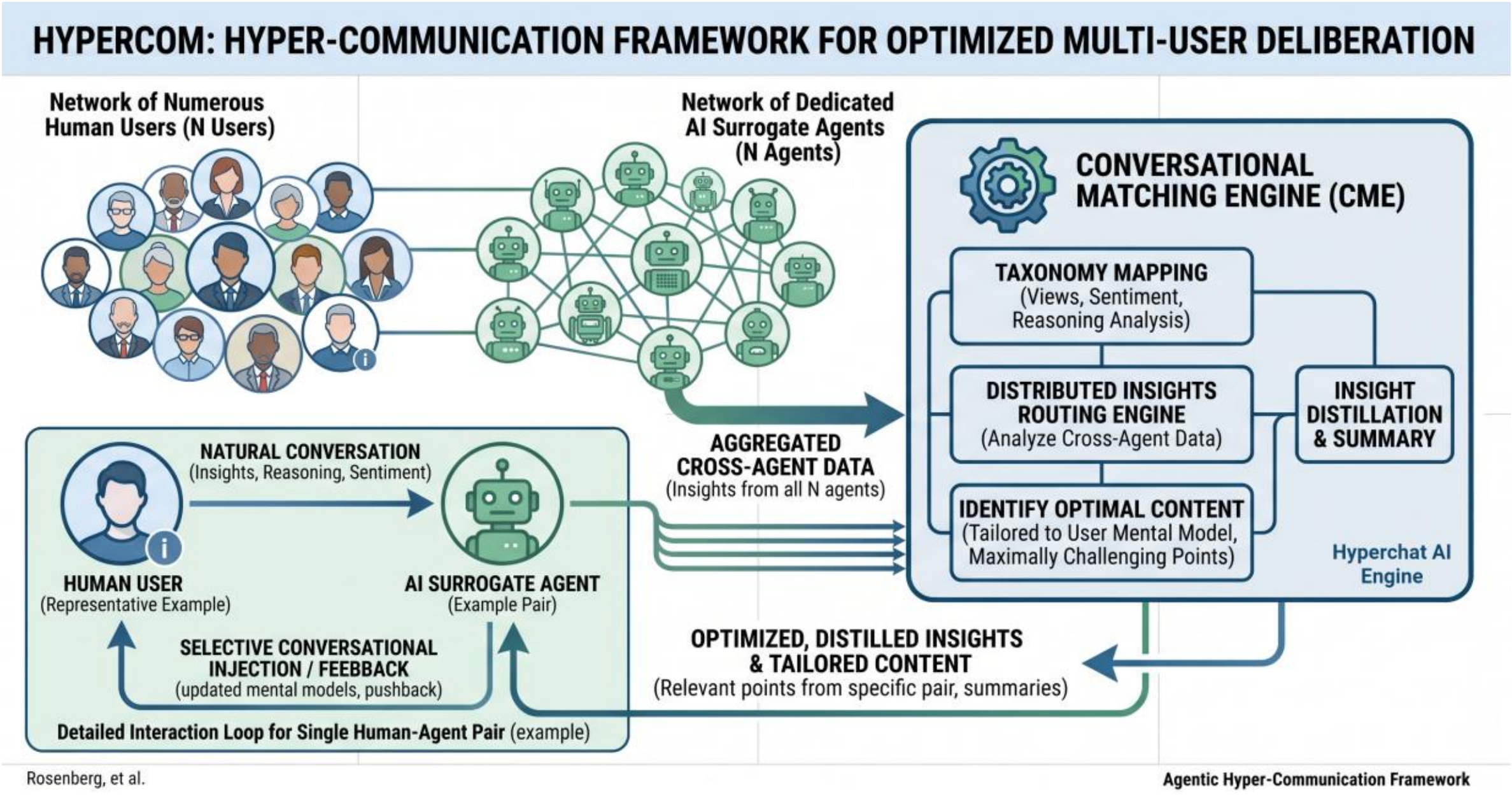

Figure 2: Hypercom – an agentic hyper-communication framework for optimizing multi-user deliberations

## 2.1 Method

We conducted a groupwise experiment to evaluate the collaborative performance of networked human teams tasked with solving the two different “hidden profile” problems described above (Scenario A and Scenario B). A total of 105 participants were assigned to 15 teams, each with 7 or 8 members. All teams completed Scenario A first, followed by Scenario B. However, the order of experimental conditions was randomized: some teams solved Scenario A using a traditional chat room (i.e., discussing their respective clues in a single group conversation) followed by Scenario B using the novel hyper-communication structure (i.e., discussing their respective clues only with a dedicated Conversational Surrogate Agent), while other teams worked in the reverse order, first using hyper-communication to solve Scenario A, followed by traditional chat to solve Scenario B.

The scenarios were developed and tested to ensure they were equivalent in level of difficulty. They were structurally identical, each featuring a pool of 10 potential suspects and an equivalent baseline set of evidence. The clue structure was distributed similarly in both scenarios such that, when at least two clues were combined from each team member, the team could logically eliminate nine of the suspects and pinpoint the single guilty individual.

This structural manipulation isolated the impact of collaboration method, traditional communication vs hyper-communication. The core metrics tracked for each trial were (a) solution accuracy and (b) the time required to converge on the correct solution. Because this task was designed to be solvable by a large majority of teams within the 16 minutes provided, the primary value used to compare traditional group discussions to hyper-communication discussions was the Convergence Time (CT). This is measured from the start of each session (i.e., when the hidden clues were distributed and the group was instructed to review the information and start collaborating) until a threshold level of collective agreement was reached among group members and did not dip down below that threshold before the 16 minutes ran out. This threshold metric was determined computationally using the following automated process that was deployed consistently and objectively across all trials:

During each trial, an LLM-powered evaluation module processes the team’s conversational dialogue in real-time and identifies for each member, (a) which suspects they expressed could be guilty, (b) which they expressed could be ruled-out, (c) their reasoning associated with each assessment, and (d) the strength of their conviction associated with each assessment (i.e., their expressed level of certainty). Thus, for each individual, a time varying metric was tracked indicating that member’s “support” for each suspect being the likely guilty party. For example, if a team member was torn between three possible suspects at a given moment in time, but leaned slightly towards one of them, they might be assessed as having 30% support for Suspect A, 30% support for Suspect B, and 40% support for Suspect C.

Because each participant learned new information during the group deliberation (through exposure to clues from other participants), their Support levels changed significantly over time, for example flipping from *likely guilty* to *likely innocent* as exonerating evidence was revealed. These values were normalized and aggregated in real-time across all team members resulting in a time-varying level of Collective Support with respect to each of the 10 suspects. Each value ranged from 0% (i.e., no suspicion a suspect is guilty) to 100% (i.e., full agreement the suspect is guilty).

Using the time-varying feed of Collective Support, the data could be analysed at the end of each trial to determine the Convergence Time representing how long it took for that team to reach consensus in their final answer. Convergence Time was defined as the first timestamp when (a) the Collective Support for the top suspect reached or exceeded 55%, and (b) the Collective Support did not dip below that threshold during the remaining trial time. The 55% threshold was used to ensure a majority of collective sentiment was directed towards a single suspect while filtering out minor fluctuations near a parity split (50%). Groups failing to reach 55% support prior to session completion were assigned a Convergence Time of 16 minutes, the maximum task duration. Fig 3. shows an example of time-varying Collective Support and identification of Convergence Time.

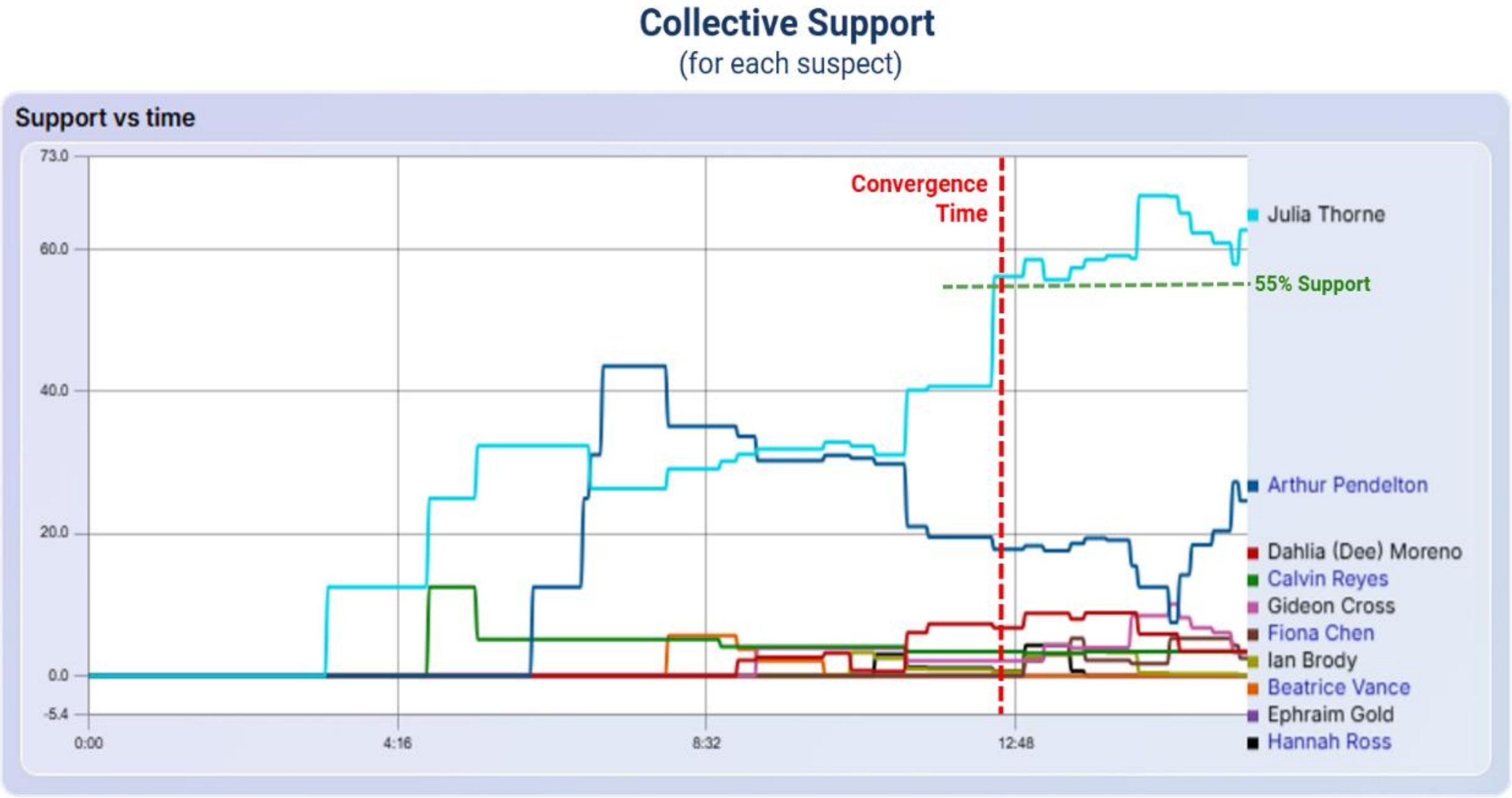

Figure 3: Time-varying chart showing Collective Support for each of the suspects and Convergence Time denoted.

Thus, for each trial in this study, two performance metrics were tracked: (i) the accuracy – did the group converge on the correct suspect within the allotted 16 minutes, and (ii) the time required to converge on that suspect by reaching over 55% Collective Support across team members (and not dipping below the 55% mark prior to the end of the 16-minute period). It is important to note that two of the N=30 trials were disqualified from data analysis because of technical errors that disrupted participant access to the clues.

## 2.2 Results and Analysis

As shown in Table 1 below, the solution accuracy was consistently high across all trials (>90%), with nearly all teams converging on the correct answer (i.e., the guilty suspect) within the 16 minutes provided. This confirms that the hidden profile tests were designed with an appropriate difficulty. More importantly, it demonstrates that the human teams using the novel hyper-communication architecture were able to collaboratively solve a complex problem without any member directly interacting with any other member and did so with the same accuracy rate as the teams that engaged in direct groupwise conversation.

Table 1: Results (Traditional vs Hyper-communication)

| Discussion Structure | N | Acc. | Avg. Conv. Time |
| --- | --- | --- | --- |
| One Large Conversation | 13 | 92.3% | 14.31 |
| Hyper-communication | 15 | 93.3% | 11.59 ($p=.023$) |

This is a significant finding, as it demonstrates for the first time that distributed human teams can solve complex problems through a network of intervening AI agents, even though those problems required that multiple pieces of critical information be provided by every member of that team and combined in order to reach that solution. This addresses the first objective of this study which was to assess whether the novel concept of hyper-communication is a viable means for distributed human collaboration.

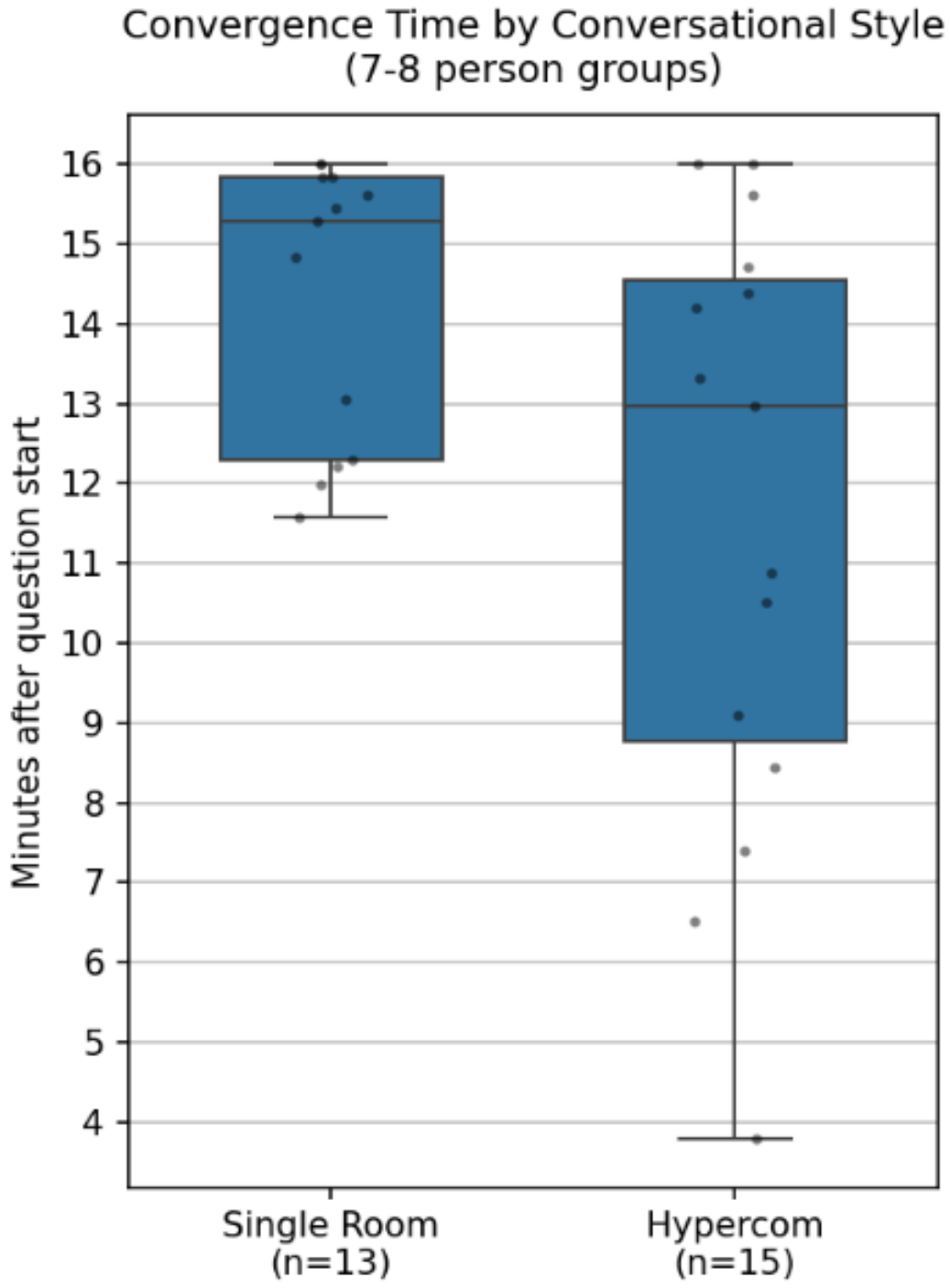

Figure 4: Task Time (Control vs Hyper-communication)

Looking next at the Convergence Times across the 28 trials, we see a significant performance difference based on communication structure used. As shown in Fig 4., when groups deliberated together using hyper-communication, they solved the problem in an average of **11.59** minutes. When they used traditional group chat, they solved the problem with an average Convergence Time of **14.31** minutes. This is a significant finding for several reasons. First, it shows that hyper-connected teams achieved a similar observed accuracy as the traditional group discussions (93% vs 92%). Second, the hyper-communication conversations yielded a statistically significant reduction in task completion time of **19%** ($p=.023$), accelerating average decision-making time by an impressive 2.7 minutes.

To test independence of the hyper-communication effect from potential scenario-order effects (Scenario A vs. Scenario B), a Linear Mixed Model (LMM) was fit to the 28 trials shown in Table 1, specifying random intercepts for team identifier. This ensures that improvements in convergence time are not caused by the experience in learning the hidden profile test, but by the conversational structure.

$$
\begin{aligned}
\textit{Convergence Time} & \\
& \sim \textit{Hypercom} \\
& + \textit{Scenario} \\
& + (1 \mid \textit{Team ID})
\end{aligned}
\tag{1}
$$

Table 2: Linear Mixed Model Comparison

| Effect | Coefficient | p-value | 95% CI |
| --- | --- | --- | --- |
| Hypercom | -2.56 | .015 | [-4.93, -0.52] |
| Scenario B (vs A) | -1.14 | .333 | [-3.44, 1.16] |

As shown in Table 2, this model confirms a robust main effect for the novel hyper-communication method. Controlling for session clustering and task scenario, Hypercom reduced average decision time by 2.56 minutes ($p=.015$, 95% CI: [-4.93, -0.52]) after adjusting for the effect of the scenario-order. The effect associated with Scenario A versus Scenario B was not statistically significant ($p=.333$). Because Scenario A was always administered first and Scenario B second, the effect of scenario presentation order cannot be separately estimated.

When considered together, the fact that hyper-communication groups matched the accuracy of traditional groups and did so with a 19% reduction in average task time, suggests that (i) connecting teams through intervening hyper-connected AI agents did not degrade the ability of the collaborating team to share information and make meaningful deductions, and (ii) the hyper-communication intervention was successful in enabling each team member to perform with greater efficiency, likely because they could better focus on their primary task (analyzing the clues given to them and reporting insights discovered) without being interrupted by groupwise comments from other members that were not necessarily relevant to their own deliberations.

# 3 CONCLUSIONS

In this study, we developed a hidden profile testing protocol and used it to rigorously evaluate an agentic hyper-communication framework that was designed to address the limitations of traditional many-to-many communication structures, including the turn-taking bottlenecks and cognitive overload that often hinder distributed, multi-tasking teams.

By pairing individual human team members with dedicated Conversational Surrogate Agents, and hyper-connecting those agents such that they could share relevant insights between and among any subset of human team members, the system enables parallelized, synthesis-driven information exchange across distributed human teams without requiring direct human-to-human conversational interaction.

Through a rigorous comparative evaluation using a complex distributed "hidden profile" task that required the collaborative aggregation of at least two unique insights from every team member, we demonstrated that networked human teams operating through intervening agent surrogates maintain high task accuracy (>93%) while achieving a statistically significant 19% reduction in decision convergence time ($p=0.023$) as compared to conventional group chat environments.

These findings confirm that intervening AI agents can effectively distill, route, and contextualize critical deliberative insights across a team without degrading collective intelligence or reducing decision accuracy. By insulating team members from many-to-many conversational crosstalk and reducing the need for continuous conversation stream monitoring, the hyper-communication architecture allows individual team members to focus on localized analytical tasks while remaining dynamically synchronized with the broader operational goals, situational awareness, and collective progress of the group.

This framework offers immediate utility for high-stakes, time-sensitive domains such as command-and-control, emergency response, cybersecurity threat assessment, operational crisis management, and medical triage where distributed participants must synthesize fragmented intelligence under high cognitive load and tight time constraints.

Future work will focus on testing a wider variety of collaborative tasks, exploring the effectiveness across larger teams and assessing performance under noisy or incomplete data conditions, and evaluating *expertise-aware information routing* wherein the CME dynamically incorporates participant domain expertise and/or functional roles to tailor information distribution prior to group-wide synthesis. Within large organizations this could enable a broad hyper-communication network with ad-hoc group formation such that the AI engine connects the right people at the right time to address a given problem. In addition, future testing will be performed using groups engaged in voice and/or video conferencing scenarios where many-to-many communication bottlenecks are even more severe. Additionally, further research is needed to explore hybrid scenarios that selectively mix many-to-many, some-to-some, and hyper-connected communication networks as task dynamics require.

# ACKNOWLEDGEMENTS

This study was conducted with research funding from the United States Air Force under AFWERX contract FA864926P0228 entitled *Hyper-Communication for Optimized Command and Control (Hypercom)*.